# A Programmable CMOS-Magnetic Tunnel Junction Probabilistic Ising Machine for Real-World Optimization in Computational Biology

Yihan He[1†*], Shuhan Yang[1†], Yingna Huang[1], Chao Fang[1], Youwei Bao[1], Xiao Gong[1], Jerald Yoo[2], Hyunsoo Yang[1*], and Gengchiau Liang[3 *]

[1]Department of Electrical and Computer Engineering, National University of Singapore, 117583 Singapore
[2]Department of Electrical and Computer Engineering, Seoul National University, Republic of Korea
[3]Industry Academia Innovation School, National Yang-Ming Chiao Tung University, Hsinchu, Taiwan

[†]These authors contribute equally;
[*]Email: yihan_he@u.nus.edu; eleyang@nus.edu.sg, gcliang@nycu.edu.tw

***Probabilistic computing based on stochastic nanodevices has emerged as a promising approach for solving complex combinatorial optimization problems by exploiting intrinsic physical randomness. However, experimental probabilistic Ising machines (PIMs) have predominantly been validated using synthetic benchmarks, leaving their capability for solving real-world optimization problems largely unexplored. Here, we demonstrate a programmable spin-transfer-torque magnetic tunnel junction (STT-MTJ)-based PIM for hardware acceleration of RNA secondary-structure (RNA-SS) prediction. We formulate RNA-SS folding as a maximum-weight independent set problem using a stem-graph representation and directly implement it on an FPGA-controlled STT-MTJ PIM, where intrinsic stochastic magnetization switching enables probabilistic exploration of the energy landscape. The system experimentally solves a short RNA folding instance with exhaustive ground-state verification and predicts the secondary structure of a 73-nucleotide alanine tRNA with 37 candidate vertices at a dynamic power consumption of 0.2W. The predicted structure fully agrees with the reference structure from RNA 2D Templates, successfully reproducing the characteristic cloverleaf architecture of tRNA. This work establishes a direct link between physical probabilistic computing and biologically meaningful optimization, highlightng the potential of STT-MTJ-based PIMs as scalable hardware platforms for solving real-world interdisciplinary scientific problems.***

## Introduction

Probabilistic computing (p-computing) based on probabilistic bits (p-bits) has emerged as a hardware-efficient paradigm for solving optimization[1–5]and inference problems[6,7]. Unlike deterministic binary bits, p-bits stochastically fluctuate between bipolar (+1/−1) or binary (0/1) states with input-tunable output probabilities. Built upon physics-inspired energy-based models, networks of interacting p-bits, including probabilistic Ising machines (PIMs) and probabilistic

Boltzmann machines (PBMs), exploit device-native stochastic dynamics to explore complex energy landscapes. This framework has stimulated diverse hardware implementations of p-bits, including CMOS circuits[8–10], magnetic tunnel junctions (MTJs)[3,4,11–15], memristive devices[16–18], and other intrinsically stochastic nanodevices[19–24]. By harnessing physical randomness from these emerging devices, p-computing systems provide a promising hardware approach for accelerating challenging combinatorial optimization problems (COPs). Across a range of standard benchmark problems, p-computing platforms have demonstrated remarkable progress in solution quality, computational speed, and energy efficiency. Despite this progress, a substantial gap remains between the physical demonstration of p-computing system hardware and its use for practically relevant computation. As shown in **Fig. 1a**, most experimental PIMs and PBMs have been evaluated using synthetic or abstract benchmarks, such as maximum-cut instances[25–29], integer factorizataion[1–3,30], Boolean satisfiability[2,31–34], and graph coloring[35–37]. Although valuable for characterizing hardware performance, these benchmarks provide limited evidence the ability of probabilistic machines to handle structured real-world constraints. Moreover, reaching a numerically defined ground state does not necessarily establish the validity of the corresponding solution in the original application domain. Extending probabilistic machines to such real-world problems is therefore essential for assessing their computational capability, applicability, and practical value. Recent applications of Ising machines and quantum annealers to traffic-flow optimization[38], autonomous control[39], financial portfolio optimization[40], and drug discovery[16,41–43], have begun to address this gap, but remain relatively sparse. Driven by the rapid growth of AI and the increasing demand for efficient decision-making in complex systems, advancing p-computing beyond canonical benchmarks toward real-world scientific workloads is therefore essential for establishing its practical computational value.

Biological problems provide particularly stringent and meaningful benchmarks, as computational predictions can often be evaluated against established biological references. RNA secondary-structure (RNA-SS) prediction represents one such representative problem, with structural references established through experimental studies and comparative sequence analyses[44,45]. Governed by complex base-pairing interactions, RNA-SSs are closely associated with molecular stability and biological function, making RNA-SS folding a physically grounded optimization rather than an abstract energy minimization problem. Moreover, nonlocal constraints, long-range interactions, and competing structural configurations impose stringent requirements on problem encoding, and optimization efficiency.

The combinatorial nature of RNA-SS folding naturally lends itself to graph-based optimization, where candidate stems are represented as weighted vertices and their incompatibilities as graph edges. This representation enables RNA-SS prediction to be formulated as a maximum-weight independent set (MWIS) problem and subsequently mapped onto an Ising Hamiltonian for implementation on PIMs. The objective is to identify the highest-weight subset of mutually compatible stems, However, previous applications of Ising-based computing to biological problems have largely focused on theoretical formulations or numerical simulations[42,43,46,47]. Hardware demonstrations of RNA-SS prediction remain scarce[22] and have primarily relied on quantum or photonic platforms[41,48,49], which may face challenges associated with physical losses, specialized infrastructure and system scalability. These limitations motivate a biologically consistent encoding strategy and a programmable probabilistic hardware platform capable of efficiently exploring the energy landscape.

Here, we demonstrate a programmable spin-transfer-torque magnetic tunnel junction (STT-MTJ)-based PIM for experimentally solving RNA-SS prediction problems. As illustrated in **Fig. 1**, we establish a complete computational workflow bridging biological RNA-SS folding and physical probabilistic optimization. RNA sequences are first transformed into a graph representation through a stem-graph approach, where candidate stems are encoded as weighted vertices and structural incompatibilities are represented through the complementary weighted full stem graph (WFSG). This formulation converts RNA folding into an MWIS problem that can be directly mapped onto an Ising Hamiltonian (**Fig. 1b**). The resulting optimization problem is experimentally solved using an STT-MTJ-based PIM, where intrinsic stochastic magnetization switching provides the physical probabilistic dynamics required for exploring the solution space and approaching low-energy configurations (**Fig. 1c**). The selected stem sets are subsequently decoded into the RNA-SS, enabling recovery of biologically meaningful folding patterns associated with molecular functions (**Fig. 1d**).

Using this framework, we experimentally demonstrate RNA-SS prediction across different scales. For a small 25-nucleotide RNA instance, exhaustive enumeration of the energy landscape confirms that the hardware solution corresponds to the theoretical global optimum of the MWIS formulation. We further apply the STT-MTJ-based PIM to a biologically relevant 73-nucleotide alanine tRNA ($tRNA^{Ala}$) sequence containing 37 candidate stems. The hardware experimentally explores the enlarged configuration space, repeatedly reaches the ground-state energy and identifies the optimal stem combination with the highest sampling probability. The reconstructed RNA secondary structure shows complete agreement with the tRNA folding topology predicted by RNA 2D Templates (R2DT). These results bridge physical p-computing and biologically meaningful scientific computation, demonstrating the potential of PIMs as hardware platforms for solving real-world biological optimization problems.

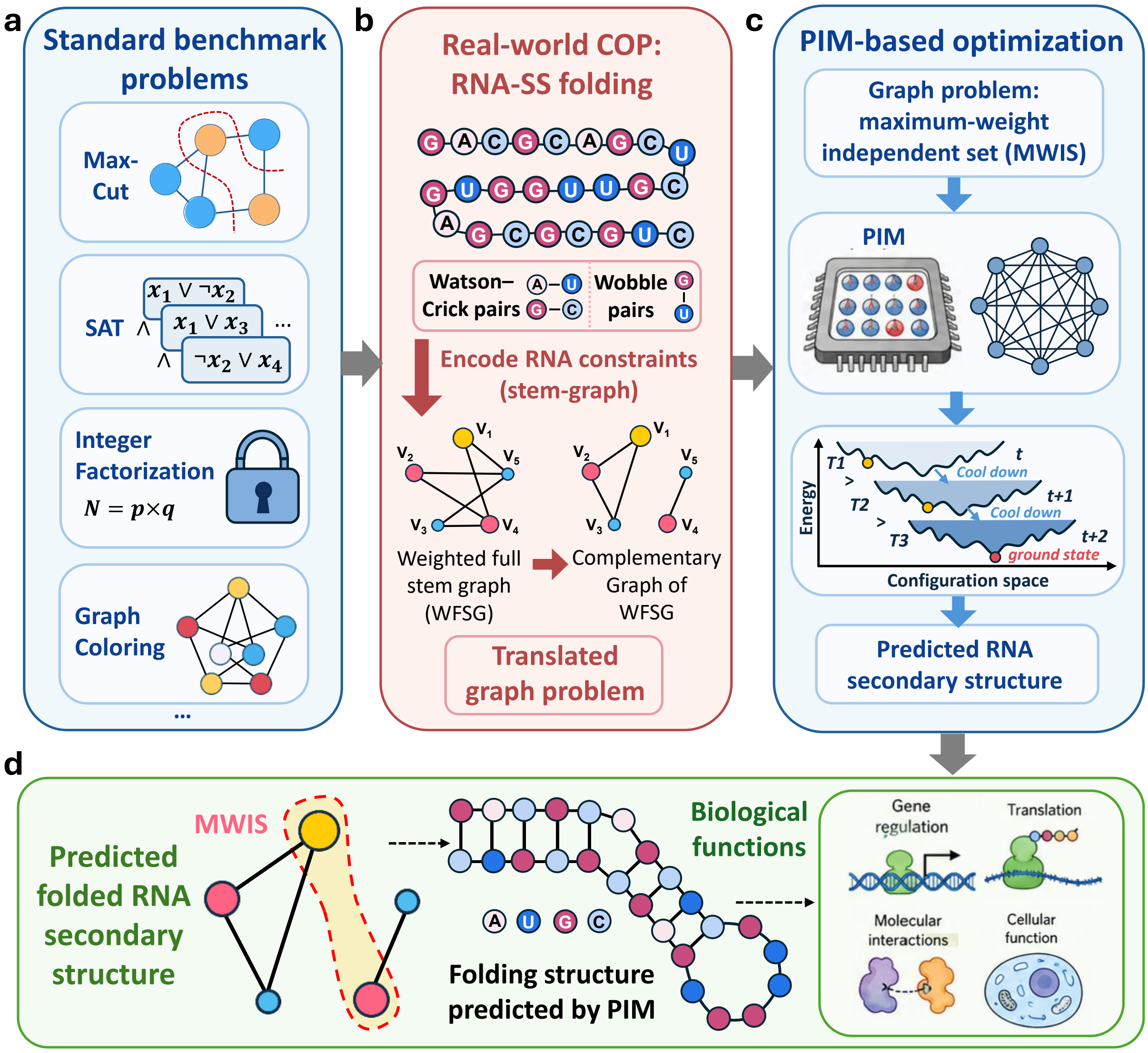

**Fig. 1 | Workflow for RNA secondary-structure (RNA-SS) prediction using a probabilistic Ising machine (PIM). a,** Representative standard combinatorial optimization problems (COPs), such as maximum-cut (Max-Cut), Boolean satisfiability (SAT), integer factorization and graph coloring. **b,** Graph-based formulation of RNA-SS prediction. Candidate base pairs are assembled into a weighted full stem graph (WFSG), and the complementary graph encodes mutually incompatible stems, thereby mapping RNA folding onto a maximum-weight independent-set (MWIS) problem. **c,** PIM-based solution of the encoded MWIS problem. The PIM explores the configuration space through stochastic annealing and converges towards low-energy states corresponding to high-quality MWIS solutions. **d,** Decoding of the selected stem set into the predicted RNA-SS, enabling recovery of biologically relevant folding patterns associated with gene regulation, translation, molecular interactions and cellular functions.

# Results

## Translation of RNA secondary-structure folding into an Ising-compatible graph problem

Accurate prediction of RNA-SS is essential because base-pairing patterns determine the accessibility, stability and interaction interfaces of RNA molecules, thereby shaping functions such as translation, gene regulation, RNA-protein recognition, and therapeutic RNA design. Transfer RNAs (tRNAs), for example, adopt conserved secondary structures that enable them to act as molecular adaptors between messenger-RNA codons and amino acids during protein synthesis. Conventional RNA folding prediction approaches have primarily relied on thermodynamic modelling[50,51], comparative analysis[52] and, increasingly, machine-learning methods[50,53,54]. Despite recent significant advances in geometric deep learning[55,56] for computational biology, progress is limited by the scarcity of experimentally resolved RNA structures and the rapidly expanding conformational search space associated with long-range interactions and competing structural motifs. Conventional deterministic processors also lack native support for the parallel exploration of competing folding configurations. Emerging computing platforms have therefore begun to explore RNA-SS folding as a real-world optimization workload. Gaussian boson sampling[41] and stochastic ferroelectric tunnel junction (FTJ)-based p-bit hardware[22] have demonstrated the potential of graph-based sampling and probabilistic optimization in RNA-SS prediction. However, the photonic implementation requires specialized equipment and suffers from photon loss, whereas the FTJ-based demonstration remains largely simulation based. A hardware-compatible probabilistic Ising formulation that retains biological constraints and supports direct validation against established structural references is therefore still lacking.

Inspired by a stem-graph representation[57], we formulated RNA-SS prediction as a MWIS problem that can be directly encoded onto an Ising Hamiltonian. In this representation, each feasible RNA stem is treated as a graph vertex, while the compatibility relationship between stems determines the connectivity of the graph. The vertex weight is defined by the number of paired bases within each stem, reflecting the contribution of the corresponding stem to the final structure. Therefore, identifying the optimal RNA folding configuration is equivalent to selecting a subset of mutually compatible stems with the maximum accumulated weight.

To illustrate this graph-based encoding process, we first considered a representative 25-nucleotide RNA sequence 2QUX from Protein Data Bank (PDB) as shown in **Fig. 2a**. Candidate stems were generated using the stem-identification algorithm adapted from Ref. [57], subject to a minimum stem-length constraint of three base pairs (**Fig. 2b**). Each identified stem is subsequently represented as a vertex, with its pairing length assigned as the vertex weight. By collecting all possible stem candidates, a fully connected graph is constructed (**Fig. 2c**). A compatibility analysis is then performed to determine whether two candidate stems can simultaneously exist within the same secondary structure. The resulting WFSG is shown in **Fig. 2d**, where vertices represent feasible stems, vertex weights indicate the corresponding stem lengths, and edges connect mutually compatible stems. To convert the folding problem into a graph optimization problem that can be efficiently addressed, the complementary graph of the WFSG is constructed (**Fig. 2e**), in which edges indicate incompatible stem pairs that cannot be selected simultaneously. Based on this complementary graph representation, RNA-SS prediction can be formulated as an MWIS problem. The objective is to identify a subset of vertices with the maximum total weight while ensuring that no two selected vertices are

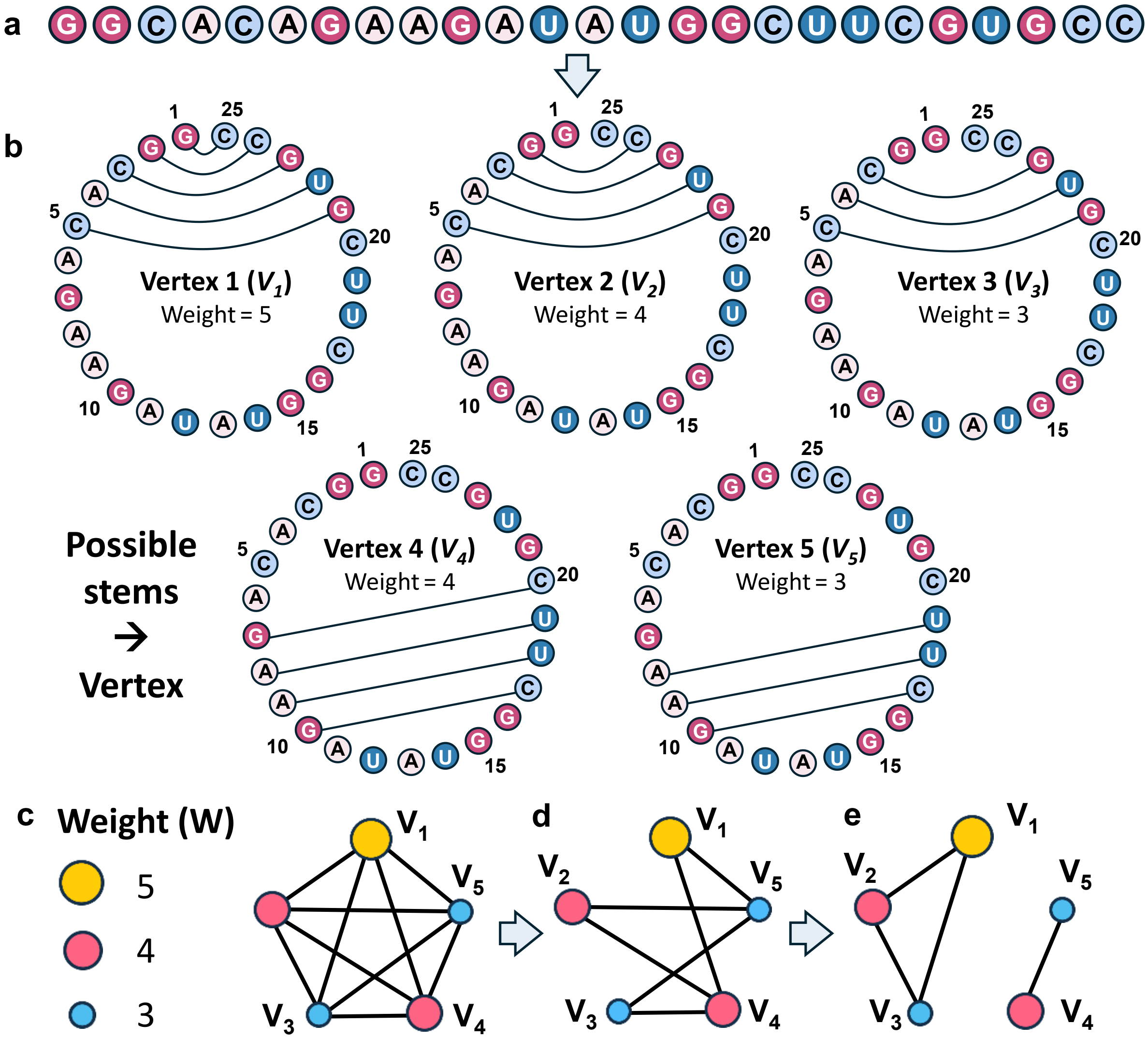

**Fig. 2 | Graph-based encoding of short RNA-SS prediction. a,** Example 25-nucleotide-length RNA sequence 2QUX from Protein Data Bank. **b,** Schematic construction of the stem graph by enumerating all candidate stems subject to a minimum stem-length constraint of more than three base pairs. **c,** Initial full stem graph constructed from all candidate stems without compatibility analysis. **d,** Weighted full stem graph (WFSG) of the 2QUX RNA sequence after compatibility check, in which each vertex represents a candidate stem, the vertex weight denotes the corresponding stem length, and each edge connects two stems that can coexist in the same secondary structure. **e,** Complementary graph of the WFSG, in which edges connect mutually incompatible stems.

connected in the complementary graph. The corresponding optimization function is defined as:

$$E(\boldsymbol{x}) = -A \cdot \sum_{i=1}^{N} b_i x_i + P \cdot \sum_{i<j}^{N} J_{ij(\overline{G_{WFSG}})} x_i x_j \tag{1}$$

where $x_i \in \{0,1\}$ denotes the selection state of candidate stem $i$, with $x_i = 1$ indicating that the stem is included in the predicted structure and $s_i = 0$ otherwise. $b_i$ is the weight of stem $i$, representing to the pairing-base length of the corresponding stem, while $J_{ij}$ represents the adjacency matrix of the complementary graph of WFSG, where $J_{ij} = 1$ indicates that two stems are incompatible and cannot be simultaneously selected. The scaling parameter $A$ controls the contribution of the vertex-weight term to the total energy, whereas $P$ sets the penalty strength for structural conflicts.

Here, the first term favors the selection of stable or biologically plausible stems by minimizing the energy to maximize the total vertex weight. The second term penalizes the simultaneous selection of incompatible stems that violate structural constraints, such as nucleotide overlaps or prohibited topological interactions. Parameters $A$ and $P$ must be appropriately balanced to favor high-weight stem selection while reliably suppressing incompatible configurations. Consequently, the minimum-energy configuration corresponds to the MWIS, which identifies the optimal subset of stems that can simultaneously coexist within a valid RNA-SS. Because no two selected vertices are connected in the complementary graph, the selected stems are mutually compatible in the original WFSG and collectively represent a physically feasible folding configuration under the predefined structural constraints.

To map the MWIS onto a hardware-compatible Ising formulation, the binary variables are then converted into spin variables using $x_i = (1 + \sigma_i)/2$, where $\sigma_i \epsilon \{-1, +1\}$. After substitution, the Hamiltonian can be expressed in the standard Ising form:

$$H(\boldsymbol{\sigma}) = -A \cdot \sum_{i=1}^{N} b_i (\frac{\sigma_i + 1}{2}) + P \cdot \sum_{i<j}^{N} J_{ij(\overline{G_{WFSG}})} (\frac{\sigma_i + 1}{2})(\frac{\sigma_j + 1}{2}). \tag{2}$$

where in the hardware implementation, $A = 2$ and $P = 8$ were selected to balance the contributions of stem optimization and constraint enforcement while maintaining integer-valued parameters within the programmable range of the PIM. This mapping transforms the biologically defined RNA-SS folding into a set of programmable local bias and pairwise coupling matrices, enabling direct implementation on the STT-MTJ-based PIM.

We next applied the proposed graph-based encoding framework to a biologically relevant 73-nucleotide alanine tRNA (Accession number AE017159) from *Chlamydophila pneumoniae* (**Fig. 3a**):

r = GGGUA UUAGC UCAGU UGGUA GAGCG CAACA AUGGC AUUGU UGAGG UCAGC GGUUC GACCC CGCUA UGCUC CAU.

This RNA molecule provides an appropriate testbed for hardware-based RNA-SS prediction because of its well-characterized cloverleaf architecture and established structural references. Moreover, its intermediate sequence length generates a sufficiently complex stem-interaction network while remaining compatible with the current scale of the STT-MTJ-based PIM. Using the stem-generation workflow described above, the 73-nucleotide sequence was converted into a WFSG containing 37 candidate stems (**Fig. 3b**). Each vertex represents a feasible stem identified from the RNA sequence, with the vertex size indicating its corresponding pairing length, while graph connectivity describes the coexistence relationship between different stems. Compared with the small-scale 2QUX example, the tRNA sequence produces a substantially denser interaction network, reflecting the increased complexity of the possible folding configurations. The complementary WFSG was subsequently constructed (**Fig. 3c**) for hardware implementation. In this representation, connected vertices indicate mutually incompatible stems that cannot be simultaneously selected in the same secondary structure. The resulting graph therefore directly defines the coupling relationships required for the Ising formulation implemented on the PIM hardware. The distribution of the 37 candidate stem weights is summarized in **Fig. 3d**, where the pairing lengths range from 3 to 6 bases and determine the relative contribution of each stem to the optimization objective. The corresponding adjacency matrix of the complementary WFSG is shown in **Fig. 3e**, providing the programmable interaction map for the 37-spin Ising system.

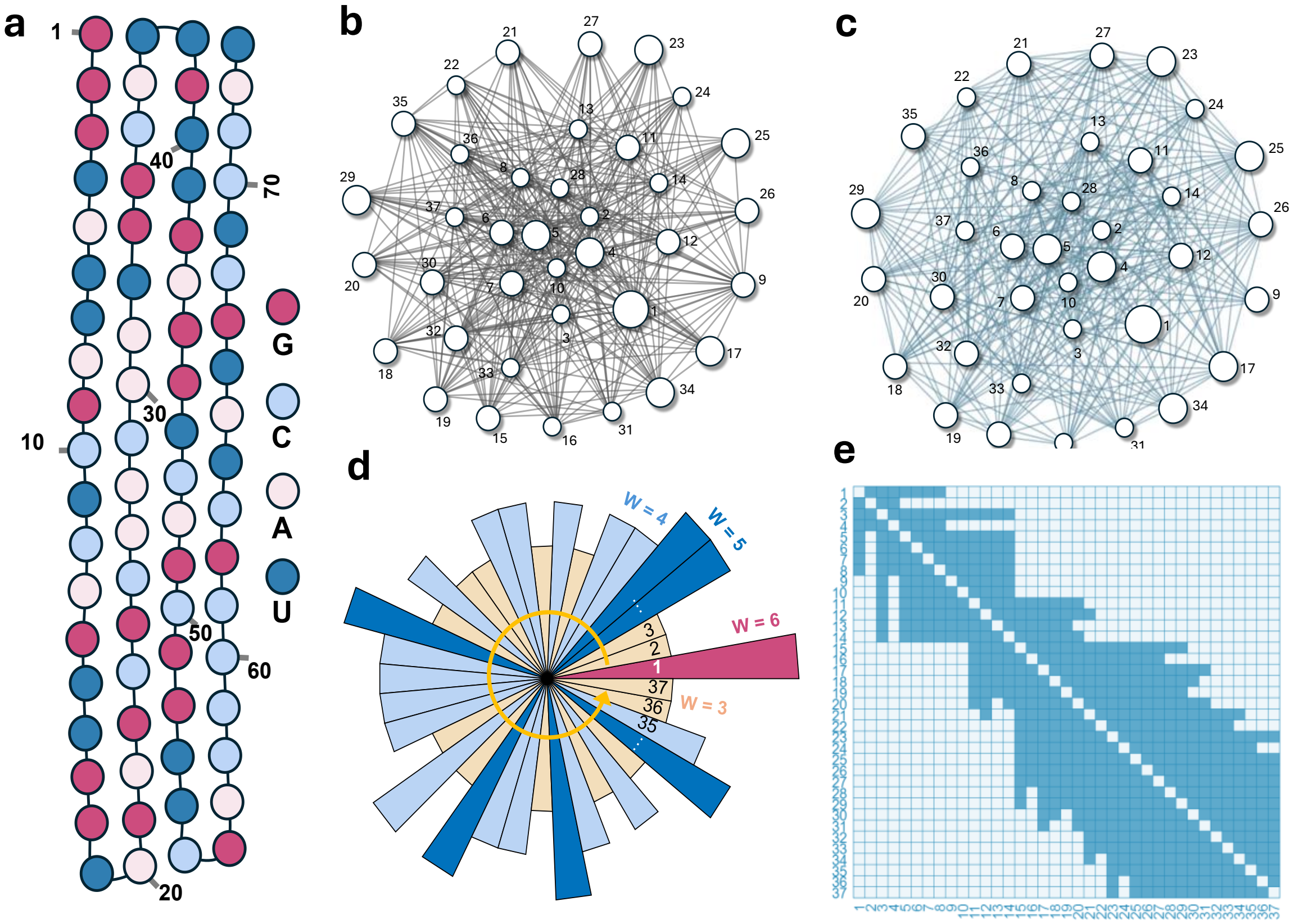

**Fig. 3 | Graph-based encoding of an alanine tRNA sequence for secondary-structure prediction. a,** Nucleotide sequence of $tRNA^{Ala}$ (accession number AE017159) **b,** 37-vertex weighted full stem graph (WFSG) comprising 37 candidate stems, constructed using the stem-graph representation. Each vertex denotes a feasible stem, the vertex size indicates its pairing length, and edges connect stems that can coexist in the same secondary structure. **c,** Complementary graph of the WFSG, in which edges connect mutually incompatible candidate stems. **g,** Circular representation of the 37 candidate vertices and their corresponding vertex weights. **h,** Adjacency matrix of the complementary WFSG, with dark entries indicating connected vertex pairs.

## Experimental demonstration of probabilistic Ising machine based on STT-MTJs

The experimental PIM is implemented using the intrinsic stochastic switching of STT-MTJs, as summarized in Fig. 4. A COP is first mapped onto an Ising Hamiltonian, $H(\boldsymbol{s}) = -\sum_{i<j} J_{ij} s_i s_j - \sum_i h_i s_i$, where $s_i \epsilon \{-1, +1\}$ denotes the state of the $i$ −th spin, $J_{ij}$ represents the pairwise coupling, and $h_i$ is the local bias. The effective input applied to each spin is calculated as $I_i = \sum_j J_{ij} s_j + \sum_i h_i$. The ground state of this Hamiltonian corresponds to the optimal solution of the encoded problem. Unlike deterministic optimization hardware, the PIM updates the spin states probabilistically, allowing the system to explore different configurations and escape local energy minima during iterations.

**Fig. 4a** shows an optical micrograph of the fabricated STT-MTJ array chip, in which the stochastic MTJ devices serve as the physical probabilistic units. Each STT-MTJ device consists of a fixed reference magnetic layer and a switchable free magnetic layer separated by a thin MgO tunnelling barrier. The parallel and antiparallel magnetization configurations exhibit low- and high-resistance states, respectively, which are mapped onto the binary spin states $s_i = +1$ and $s_i = -1$. When a perturbation pulse is applied near the switching threshold, spin-transfer torque competes with thermal fluctuations, resulting in intrinsically stochastic magnetization reversal. The voltage-dependent stochastic switching mechanism is illustrated in **Fig. 4b**. At a low perturbation voltage, the spin-transfer torque is generally insufficient to overcome the energy barrier separating the two magnetization states, and switching occurs only occasionally. At an intermediate voltage, the applied torque becomes comparable to the switching threshold, producing an approximately balanced probability of remaining in or transitioning to the opposite state. At a high voltage, the energy barrier is more readily overcome, and switching is strongly favored. Therefore, the applied voltage provides a direct means of continuously controlling the probability of the binary MTJ output. For a 1-transistor-1-MTJ structure, **Fig. 4c** presents the measured switching probability, $P_{\mathrm{sw}}$, as a function of the applied perturbation voltage. The switching probability increases monotonically from nearly zero to almost unity over a relatively narrow voltage range, exhibiting the characteristic sigmoidal response required for probabilistic spin updates. Representative operating points at low, intermediate, and high voltages are highlighted on the curve. These points correspond to switching probabilities of approximately 0%, 50%, and 100%, respectively. The continuous voltage-to-probability conversion enables the effective Ising input calculated from $J_{ij}$, $h_i$, and the current spin configuration to be translated into the update probability of each physical spin. To provide a hardware-compatible probabilistic activation function, the experimentally measured probability-voltage characteristics are transformed into the normalized input-output response shown in **Fig. 4d**. After calibration, a dimensionless Ising input near zero produces an output probability close to 0.5, whereas increasingly positive or negative inputs drive the probability toward one or zero, respectively. This calibrated sigmoid characteristic approximates the nonlinear response required for Gibbs-like stochastic updates,

$$P(s_i^{new} = 1) = \frac{1}{1 + exp(-\beta I_i)}, \tag{3}$$

where $\beta$ denotes the effective inverse temperature. Increasing $\beta$ during the optimization process can make the response steeper. Here it is a constant in our hardware settings.

**Fig. 4e** shows representative binary output sequences obtained at the three selected voltage levels. Under a high-voltage perturbation, the output predominantly occupies the switched state, yielding a measured probability of approximately 95.0%. At the intermediate voltage, the two binary states occur with nearly equal frequency, corresponding to a probability of approximately 49.8%. In contrast, the low-voltage condition produces only occasional switching events, with a probability of approximately 4.2%. These experimentally measured pulse sequences confirm that the STT-MTJ operates as a controllable physical random number generator rather than as a deterministic threshold device. The true randomness required for solution-space exploration is therefore generated directly by the magnetic devices without relying exclusively on digitally synthesized pseudorandom numbers.

The complete hardware platform is shown in **Fig. 4f**. The system comprises an FPGA control board and an MTJ board containing 256 STT-MTJ devices, together with multichannel digital-to-analog converters (DACs) and analog-to-digital converters (ADCs). At every update cycle, the FPGA reads the current MTJ resistance states through the ADC channels and constructs the spin vectors. It then performs multiply-accumulate operations between the programmed coupling matrix $\boldsymbol{J}$ and the spin vector $\boldsymbol{s}$, adds the local-field vector $\boldsymbol{h}$, and calculates the effective input of each spin. These inputs are converted into device-specific voltage pulses by the DAC channels and simultaneously applied to the corresponding MTJs. After stochastic switching, the new resistance states are sampled and returned to the FPGA for the next iteration. Custom FMC-IPEX interfaces provide communication between the FPGA and the MTJ board. **Fig. 4g** shows photographs of the FPGA platform and the MTJ array board, on which the individual MTJs are mounted on multiple breakout modules. During Ising optimization for the RNA-SS formulated MWIS problem, the FPGA initially loads the coupling matrix and local biases associated with the target problem and initializes the MTJ spin states. The effective fields are subsequently recalculated from the updated spin configuration at each iteration. An annealing schedule can be implemented by progressively increasing the gain applied to the effective inputs. At the beginning of the process, the relatively shallow sigmoid response permits frequent stochastic transitions and broad exploration of the energy landscape. As the gain increases, the MTJ update probabilities become increasingly determined by the signs and magnitudes of the local fields, causing the system to favor energy-lowering transitions and approach low-energy spin configurations. Repeated hardware-in-the-loop updates thus enable the PIM to search for the ground state of the programmed Hamiltonian.

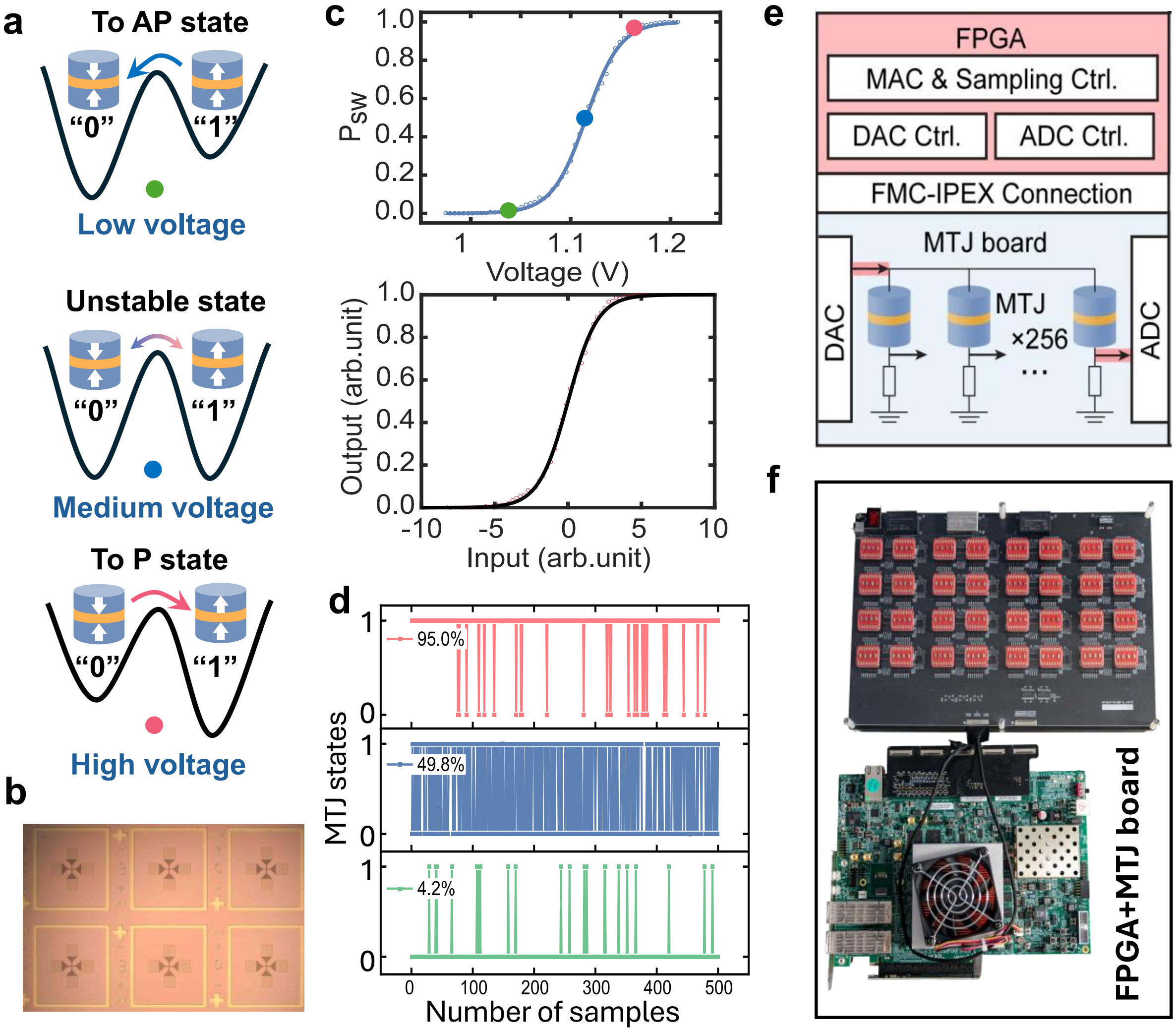

**Fig. 4 | Device characteristics and system architecture of the STT-MTJ-based PIM (20 cm×30 cm).** **a,** Optical micrograph of the fabricated STT-MTJ array chip. **b,** Voltage-dependent stochastic switching mechanism from the antiparallel (AP) to parallel (P) magnetic state. **c,** Measured switching probability to the P state ($P_{sw}$) as a function of the applied voltage, which exhibits a characteristic sigmoidal response. **d,** Calibrated sigmoidal activation response derived from time-averaged STT-MTJ output verse input. **e,** Experimental real-time state fluctuations of STT-MTJ p-bits under three typical operating points. **f,** Schematic diagram of the FPGA-controlled PIM system integrating 256 STT-MTJs with DAC/ADC interfaces. **g,** Photographs of the FPGA platform and MTJ carrier board. The STT-MTJ devices feature circular nanopillars with diameters of approximately 100 nm.

This FPGA-MTJ implementation provides a programmable platform in which digital circuitry calculates the interactions, while the STT-MTJ array physically generates stochastic spin states. The architecture can accommodate different coupling matrices and optimization problems without modifying the device array. In future implementations, the interaction memory, multiply-accumulate circuitry, and MTJ stochastic units could be integrated more closely using CMOS-compatible MRAM or in-memory-computing technologies.

## Experimental RNA secondary-structure prediction using the STT-MTJ-based PIM

We next experimentally evaluated the STT-MTJ-based PIM for RNA-SS prediction using the MWIS formulation described above. In this formulation, each candidate stem is represented by a graph vertex, with its weight determined by the number of paired bases, whereas edges in the complementary WFSG connect mutually incompatible stems. The resulting MWIS objective and the associated incompatibility constraints are subsequently translated into the pairwise coupling matrix $J_{ij}$ and local-bias matrix $b_i$, which are the coefficients programmed into our FPGA-MTJ platform. Following hardware sampling, the measured low-energy spin configurations are converted into selected vertex sets, mapped back to their corresponding stems and finally decoded into RNA-SSs.

We first examined the representative 25-base-length RNA sequence corresponding to PDB entry 2QUX, for which five candidate stems are identified. This small-scale instance enables exhaustive enumeration of the entire solution space and therefore provides a direct benchmark for validating the hardware output. As shown in **Fig. 5a**, the five-spin system contains $2^5 = 32$ possible configurations, each associated with a distinct Ising energy. The binary configuration (1 0 0 1 0), equivalent to the bipolar spin state (+1 −1 −1 +1 −1), selects vertices 1 and 4 while excluding the remaining three candidates. This configuration yields the minimum Hamiltonian value of $H = -31$. With a total weight of $W = 9$, this independent set achieves the maximum weight among all feasible solutions and is therefore identified as the theoretical optimum MWIS. The complete energy spectrum further reveals a clear energetic separation between this optimal state and competing configurations, allowing the experimentally sampled states to be evaluated directly against the exact ground-state solution. The selected vertices are mutually compatible and have a combined weight of $W = 9$, making them the MWIS of the encoded graph. This exhaustive energy landscape provides a direct reference against which the output of the hardware PIM can be assessed.

**Fig. 5b** shows the experimentally measured Hamiltonian over 10,000 hardware-sampling cycles. The energy fluctuates among several low-energy states as a result of the stochastic MTJ updates, while repeatedly returning to the ground-state energy of $H = -31$. This behavior demonstrates that the intrinsic device stochasticity enables continued exploration of the configuration space rather than trapping the system permanently in a single local minimum. The sampled-solution distribution is summarized in **Fig. 5c**. The ground-state independent set (1 4) is obtained with the highest probability of 46.39%, whereas the lower-weight sets (2 4),

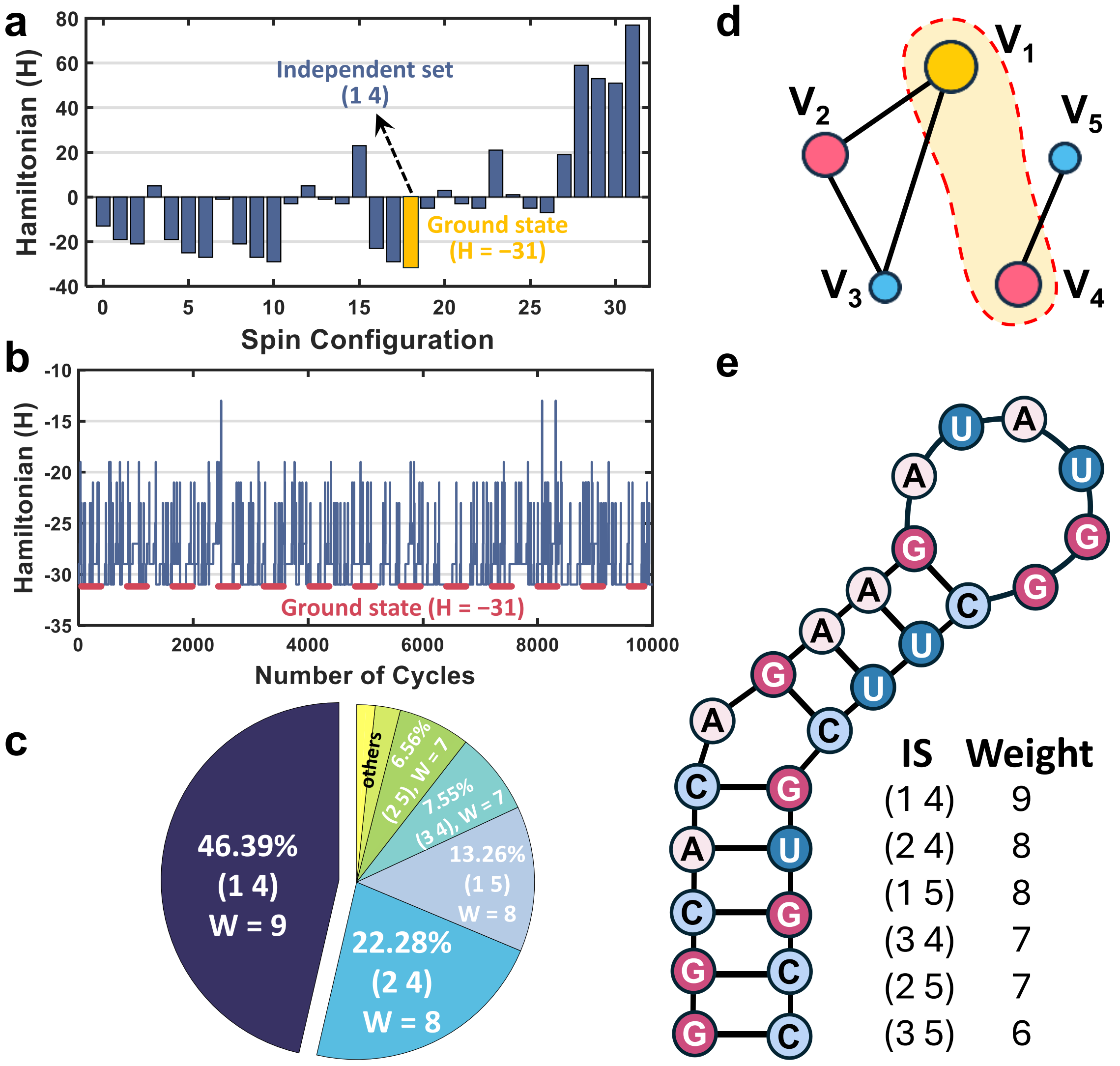

**Fig. 5 | Experimental prediction of RNA secondary structure (RNA-SS) for a representative small-scale instance using the PIM hardware.** **a,** Energy landscape of all 32 possible spin configurations. The binary spin configuration (1 0 0 1 0), corresponding to the independent set (1 4), reaches the ground-state energy of $H = -31$. **b,** Evolution of the Ising Hamiltonian over 10,000 hardware-sampling cycles. **c,** Distribution of the sampled independent sets and their corresponding weights. **d,** MWIS identified by the PIM, with the selected mutually compatible vertices highlighted. **e,** RNA-SS reconstructed by decoding the selected stems.

(1 5), (3 4), (2 5) and (3 5) are sampled with smaller probabilities. The experimentally observed distribution therefore favors configurations with larger total stem weights, consistent with the programmed MWIS objective. The graph-level outputs of this small-scale experiment are shown in **Fig. 5d**. The PIM-selected vertices $V_1$ and $V_4$ are highlighted in the complementary graph, confirming that the hardware output satisfies the pairwise compatibility constraints. Decoding these two vertices recovers the corresponding base-paired regions in the RNA sequence and yields the secondary structure shown in **Fig. 5e**. This small instance establishes a direct connection between the Ising ground state, the experimentally sampled MWIS and the reconstructed RNA structure.

We then applied the same hardware workflow to the substantially larger alanine tRNA instance represented by 37 candidate stems. The complementary WFSG was converted into a 37-spin Ising model and sampled experimentally using the STT-MTJ-based PIM. **Fig. 6a** shows a representative experimentally measured evolution of the Ising Hamiltonian over 15,000 hardware-sampling cycles. Despite the exponentially enlarged configuration space of $2^{37}$ possible spin configurations, the PIM repeatedly converges to the minimum-energy state of $H = -2233$. The intermittent increases in energy during the evolution originate from the intrinsic stochastic transitions of the MTJ devices, which enable the system to escape metastable local minima and continue searching unexplored regions of the energy landscape. This probabilistic exploration mechanism is essential for solving complex COPs, where deterministic energy minimization may become trapped in sub-optimal configurations. During the optimization process, the overall system consumes 0.2 W of dynamic power, with the MTJ array itself accounting for 18.75 $\mu$W. The corresponding solution time (first-hit of ground state) is 1.15s, which can be further reduced through appropriate annealing methods. The distribution of sampled low-energy solutions is shown in **Fig. 6b**. Among all experimentally obtained configurations, the ground-state MWIS consisting of vertices (1 9 17 34) appears with the highest probability of 35.53% and achieves the maximum total weight of $W = 20$. Several near-optimal solutions are also sampled, including configurations with $W = 19$, reflecting the existence of multiple structurally similar RNA folding candidates with comparable stem contributions. Such probabilistic sampling behavior is consistent with the intrinsic characteristics of RNA-SS prediction, where competing stem combinations can produce closely spaced energy states. Importantly, the highest sampling probability is assigned to the global optimum, which demonstrates that the physical stochastic dynamics of the PIM naturally favor high-quality solutions rather than producing random configurations. To further verify the robustness and reproducibility of this hardware-based optimization platform, we conducted 100 independent experiments and found that the global optimum consistently exhibited the highest sampling probability in all experimental runs, yielding a success rate of 100%.

The experimentally obtained MWIS is further visualized in the complementary WFSG in **Fig. 6c**. The selected vertices (1 9 17 34) are mutually disconnected in the complementary graph, confirming that the corresponding stems do not violate any compatibility constraints and can simultaneously exist within one RNA-SS. Their individual weights are 6, 4, 5 and 5, respectively, resulting in the maximum total weight of 20. This selected spin configuration is subsequently converted back into the corresponding RNA stems, as shown in **Fig. 6d**. The decoded stems contain four base-paired regions with pairing lengths of 6, 4, 5 and 5, respectively. These stems reconstruct the characteristic cloverleaf-like architecture of $tRNA^{Ala}$, including the major structural domains required for biological functionality. The final reconstructed RNA-SS is presented in **Fig. 6e** and and shows excellent agreement with the structure predicted by R2DT[58], a well-established computational framework that predicts and visualizes RNA secondary structures using curated structural templates and covariance models derived from conserved RNA families. This agreement further supports the biological plausibility of the predicted folding configuration, especially its preservation of the characteristic tRNA cloverleaf architecture.

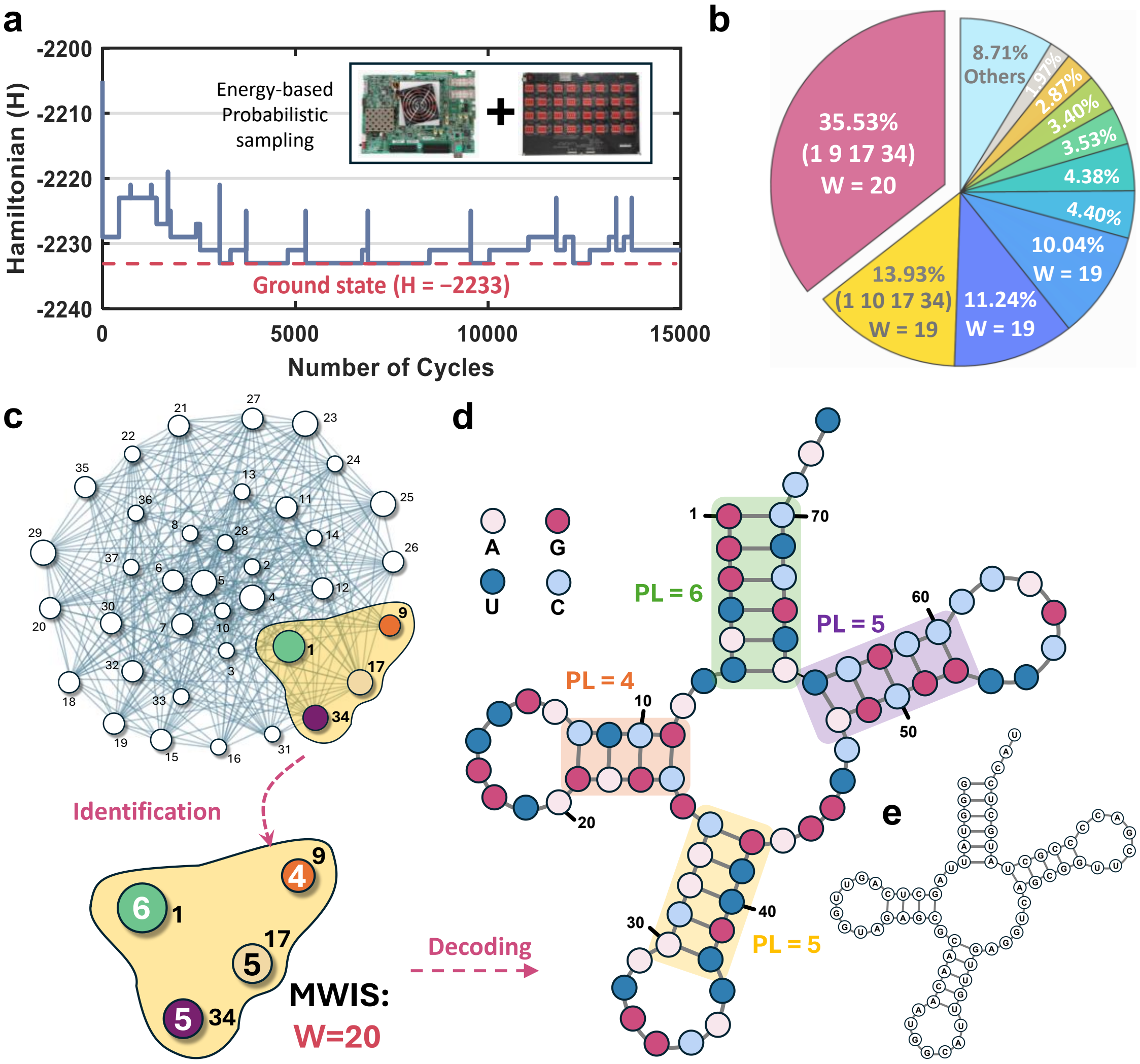

**Fig. 6 | Experimental solution of tRNA secondary-structure (RNA-SS) prediction using the PIM hardware. a,** Measured evolution of the Ising Hamiltonian over 15,000 hardware-sampling cycles, during which the PIM repeatedly reaches the ground-state energy of $H = -2233$. **b,** Distribution of the sampled low-energy solutions. The MWIS, (1 9 17 34) corresponding to the ground state is obtained with the highest probability of 35.53% and has a total weight of $W = 20$, whereas other lower-weight solutions occur with reduced probabilities. **c,** Complementary WFSG used to formulate RNA folding as an MWIS problem. The four selected vertices output by the PIM, corresponding to mutually compatible stems, are highlighted. **d,** Decoding of the selected stems into the predicted RNA-SS. The green, orange, yellow and purple regions indicate the recovered stem motifs with pairing lengths pairing length of 6, 4, 5 and 5, respectively, corresponding to the weights of selected vertices. **e,** Complete and correctly folded secondary structure of $tRNA^{Ala}$ for reference.

# Discussion

In this work, we demonstrate a hardware implementation of a PIM based on STT-MTJ stochastic devices for solving a biologically relevant optimization problem. Unlike previous PIM demonstrations that primarily focused on artificial benchmark problems, such as Max-Cut, integer factorization and Boolean satisfiability, this study extends p-computing toward a real-world scientific workload with established verifiable outcomes. By selecting RNA-SS prediction as a representative application, we establish a complete computational pathway from biological constraints to graph representation, Ising formulation, physical probabilistic optimization and structural reconstruction. Specifically, a key challenge in applying Ising-based computing to RNA folding lies in translating the complex biological constraints into a hardware-compatible optimization model. Here, we overcome this challenge by adopting a stem-graph representation, where feasible RNA stems are represented as weighted vertices and structural conflicts are encoded through the complementary graph. This formulation converts RNA-SS prediction into a MWIS problem, enabling direct mapping onto an Ising Hamiltonian. The resulting framework preserves essential RNA constraints, including stem compatibility and base-pairing preferences.

The experimental STT-MTJ-based PIM provides the physical stochasticity required for probabilistic optimization in solving the RNA-SS. Each MTJ operates as a tunable p-bit through voltage-controlled stochastic magnetization switching, while the FPGA calculates the interaction-dependent effective fields and updates the spin states through hardware-in-the-loop sampling. This architecture separates digital computation of problem-dependent interactions from device-level generation of physical randomness, allowing the same hardware platform to be reprogrammed for different COPs. Such a programmable architecture provides a practical route towards scalable p-computing systems beyond application-specific demonstrations. The RNA-SS prediction experiments further validate the capability of the proposed approach. For the small-scale 2QUX RNA instance, exhaustive enumeration of the complete energy landscape confirms that the hardware-generated solution corresponds to the theoretical MWIS optimum. The experimentally observed sampling distribution favors the ground-state independent set, demonstrating that the stochastic MTJ dynamics effectively guide the system toward high-quality solutions. For the more complex 73-nucleotide $tRNA^{Ala}$ sequence containing 37 candidate stems, the PIM successfully explores a substantially larger configuration space and repeatedly reaches the ground-state energy. The identified MWIS corresponds to four mutually compatible stems whose decoded folding pattern agrees with the established structural tRNA-SS reference. These results demonstrate that physical probabilistic dynamics can be directly utilized to solve biologically meaningful optimization problems rather than only abstract mathematical benchmarks.

To further position our approach among emerging hardware-oriented RNA-SS optimization platforms, we compare the proposed STT-MTJ-based PIM with recently reported graph-based RNA solvers (**Table 1**). Previous studies have explored RNA-SS folding optimization using quantum photonic and p-computing approaches. A universal programmable Gaussian boson sampler (GBS) demonstrated RNA structure optimization by mapping RNA folding into graph problems and experimentally solving maximum weight clique problem (MWCP) using a free-space optical quantum platform[41]. Such photonic approaches provide powerful sampling capabilities. However, their scalability can be influenced by optical losses, system complexity and the requirement for specialized experimental infrastructure. More recently, $HfO_2$-based stochastic ferroelectric tunnel junction (FTJ) devices have been proposed for p-computing and applied to RNA-SS-related optimization problems using their developed PBMs[22]. This study highlights the potential of emerging p-computing platforms for real-world COPs, although the reported 64-base RNA-SS prediction results were primarily based on simulation rather than experimentally operating hardware systems. In contrast, our work experimentally demonstrates RNA-SS prediction using a programmable STT-MTJ-based PIM containing physical stochastic devices. The combination of experimentally generated randomness, reprogrammable Ising interactions and biologically validated structural reconstruction establishes an experimental pathway toward applying probabilistic hardware to scientific optimization problems. Different physical computing paradigms therefore provide complementary advantages, with photonic systems offering strong sampling capability, emerging memristive devices offering CMOS compatibility, and MTJ-based PIMs providing intrinsic stochasticity, promising scalability and demonstrated hardware programmability.

Beyond RNA folding, the proposed framework provides a general strategy for applying PIMs to scientific and engineering problems with complex constraints. Many real-world optimization tasks, including molecular design, resource allocation, autonomous decision-making and network optimization, can be naturally represented as weighted graph problems and therefore mapped onto Ising formulations. The ability of PIMs to probabilistically explore large configuration spaces may offer advantages over conventional deterministic computing architectures, particularly for problems containing many competing solutions and rugged energy landscapes. Despite these advances, several challenges remain for future development.

First, the current FPGA-MTJ implementation relies on digital calculation of coupling interactions, which limits the achievable scalability as problem size increases. Integrating interaction memory, stochastic devices and update circuits using CMOS-compatible in-memory computing architectures could substantially improve system density and energy efficiency. Second, larger RNA molecules with more complex tertiary interactions and pseudoknot structures will require expanded graph representations and higher-order constraints. Future probabilistic architectures incorporating higher-order interactions or improved hardware parallelism may enable broader biological applications. Overall, this work demonstrates a programmable STT-MTJ probabilistic Ising machine that bridges nanoscale stochastic device physics with real-world biological optimization. By combining graph-based problem encoding, physical probabilistic sampling and experimentally validated structural prediction, this study advances p-computing from benchmark demonstrations toward practical scientific computing applications.

Table 1 | Comparison of state-of-art graph problem-based RNA-SS solvers

| Solvers | Implementation | RNA Length | Problem and Scale | Performance | |
| --- | --- | --- | --- | --- | --- |
| | | | | Scalability | Programmability |
| STT-MTJ-based PIM<br>(this work) | Expermental<br>(FPGA+256 STT-MTJ array) | 73-base | MWIS:<br>37-node/p-bits (Exp.) | Good | Good |
| GBS+Post-processing[41] | Expermental<br>(Free-space optics) | 75-base &<br>76-base | MWCP:<br>32 & 31-node/p-bits (Exp.) | Limited | Good |
| FTJs-based PBM[22] | Expermental<br>(PCB + 4×4 FTJ array) | 64-base | MIS:<br>655-node/p-bits (Sim.) | Limited | Limited |

# Methods

## Fabrication of stochastic MTJ device array chip

The multilayer stack, substrate/[W (3)/Ru (10)]$_2$/W (3)/Pt (3)/Co (0.25)/Pt (0.2)/[Co (0.25)/Pt (0.5)]5/Co (0.6)/Ru (0.85)/Co (0.6)/Pt (0.2)/Co (0.3)/Pt (0.2)/Co (0.5)/W (0.3)/CoFeB (0.9)/MgO (0.85)/CoFeB (1.2)/W (0.4)/CoFeB (0.8)/MgO (0.7)/Ta (3)/Ru (7)/Ta (5) (thicknesses in nanometers), was grown on Si wafers covered with a 300-nm-thick thermally oxidized $SiO_2$ layer, where all thicknesses are given in nanometers. The films were deposited at room temperature in a magnetron sputtering system with a base pressure below $2×10^{-8}$ Torr. Metallic layers were deposited by direct-current sputtering, whereas the MgO barriers were formed by radio-frequency sputtering. Device fabrication began with the definition of 10-$\mu$m-wide bottom electrodes using photolithography followed by Ar-ion milling. Circular MTJ nanopillars with diameters of approximately 90 nm were then patterned by electron-beam lithography and transferred into the multilayer stack through ion milling. Immediately after pillar formation, an $Si_3N_4$ passivation layer was deposited in situ by radio-frequency magnetron sputtering without exposing the devices to air. Finally, 10-µm-wide top electrodes were defined by photolithography, followed by deposition of a Ta (5 nm)/Cu (40 nm) metal stack using direct-current magnetron sputtering.

## FPGA control and printed-circuit-board implementation

The PIM control electronics were implemented using an NI-SBRIO9651 FPGA platform together with custom DAC and ADC interface boards. Sixteen 16-channel AD5767 digital-to-analog converters were used to generate the individual analogue input voltages $V_{\text{in}}$ applied to the MTJ cells through 2N7002 NMOS transistors. An additional 16-channel AD5767 provided bipolar supply voltages $V_{\mathrm{dd}}$, with one $V_{\mathrm{dd}}$ channel shared by the 16 MTJs within each processing element. The magnitude of $V_{\mathrm{in}}$ together with that of $V_{\mathrm{dd}}$ determines the current amplitude through each MTJ, whereas the polarity of $V_{\mathrm{dd}}$ controls the current direction, enabling both reset and stochastic perturbation operations. The MTJ outputs were digitized using sixteen 16-channel MAX11131 analogue-to-digital converters and returned to the FPGA for spin-state acquisition and matrix-vector multiplication. Communication between the FPGA and the data-conversion circuits was implemented through serial peripheral interface buses. The FPGA firmware and experimental control routines were developed in LabVIEW, which coordinated voltage generation, MTJ-state readout and iterative feedback calculation. The PIM was operated at a clock frequency of 12.5 kHz. With 256 MTJs capable of updating in parallel, the experimental platform can achieve an effective spin-update throughput of $3.125 \times 10^6$ spin flips per second.

## Acknowledgements

This work at the National University of Singapore was supported by FRC-A-8000194-01-00. G.L. would also like to thank the financial support from the National Science and Technology Council (NSTC) under grant number NSTC 115-2221-E-A49 -157 -MY3, 115-2112-M-A49 -023 -MY3, 112-2112-M-A49-047-MY3, 115-2640-E-007-017, and the Co-creation Platform of the Industry-Academia Innovation School, NYCU, under the framework of the National Key Fields Industry-University Cooperation and Skilled Personnel Training Act, and the Advanced Semiconductor Technology Research Center from The Featured Areas Research Center

Program within the framework of the Higher Education Sprout Project by the Ministry of Education (MOE) in Taiwan.

## Data availability

The data that support the plots within this paper and the other findings of this study are available from the corresponding author upon reasonable request.

## Code availability

The computer code and problem instances used in this study are available from the corresponding authors upon reasonable request.

## Author contributions

Y.H. (Yihan He) and G.L. conceived the study and proposed the concept of solving RNA secondary-structure folding problems using probabilistic computing. Y.H. developed the RNA folding prediction framework and performed the simulations with assistance from C.F. S.H.Y. (Shuhan Yang), Y.N.H. (Yingna Huang) and Y. B performed experiments using the magnetic tunnel junction-based probabilistic Ising machine and CMOS Ising chip, respectively. Y.H., S.H.Y. and Y.N.H. analyzed the simulation and experimental data. Y.H. and S.H.Y. drafted the manuscript with contributions from X.G., J.Y., H.Y. (Hyunsoo Yang) and G.L. All authors discussed the results and reviewed the manuscript.

# Corresponding authors

Correspondence and requests for materials should be addressed to Y.H. (Yihan He) (Email: yihan_he@u.nus.edu), H.Y. (Email: eleyang@nus.edu.sg) and G.L. (Email: gcliang@nycu.edu.tw).

# Competing interests

The authors declare no competing interests.